%% file: main.tex
\documentclass[10pt,twocolumn,letterpaper]{article}

\usepackage{cvpr}
\usepackage{times}
\usepackage{epsfig}
\usepackage{graphicx}
\usepackage{amsmath}
\usepackage{amssymb}
\usepackage{booktabs}     
\usepackage{array}        
\usepackage{placeins}
\usepackage{multirow}
\usepackage{adjustbox}
\usepackage{hyperref}

\begin{document}

\title{QHDM: Quantum Hidden Diffusion Watermarking with Variational Quantum Bottleneck}

\author{
Nidhi Soni, Richa Singh, and Mayank Vatsa \\
Indian Institute of Technology Jodhpur, India\\
{\tt\small \{p23cs0010, richa,  mvatsa\}@iitj.ac.in}
}

\maketitle
\thispagestyle{empty}

\begin{abstract}

Watermarking biometric images imposes a constraint ignored by general-purpose methods: embedded information must survive distortion and generative editing without disturbing the identity-critical features on which recognition depends. We present \textit{Quantum Hidden Diffusion Watermarking (QHDM)}, a hybrid quantum-classical diffusion framework that integrates a 14-qubit variational quantum circuit into the latent bottleneck of a diffusion U-Net. QHDM encodes a 64-bit watermark into quantum states and fuses the resulting quantum-conditioned features with latent diffusion representations, distributing watermark information across latent representations rather than pixels. A jointly trained extractor recovers the watermark from distorted and edited images. Across facial and fingerprint benchmarks, QHDM attains 99.1\% bit accuracy under clean conditions and 94.9\% bit accuracy under a suite of distortions and diffusion-based editing attacks, exceeding classical, deep learning-based, and diffusion-based watermarking baselines in robustness while maintaining comparable perceptual fidelity. Face verification accuracy decreases by less than 1\% after watermark embedding, indicating preservation of biometric identity. These results establish quantum-conditioned latent representations as a viable mechanism for robust, imperceptible, and identity-preserving biometric image watermarking.

\end{abstract}

\section{Introduction}
\input{files/1_intro}

\section{Related Work}
\input{files/2_related}

\section{Methodology}
\input{files/4_methodology}

\section{Experiments}
\input{files/5_experiments}


\section{Conclusion and Future Work}

\input{files/9_conclusion}

{\small
\bibliographystyle{ieee}
\bibliography{main}
}







\end{document}

%% file: files/1_intro.tex
Biometric images such as faces and fingerprints underpin authentication, identity verification, and forensic investigation \cite{jain2006biometrics,uludag2004biometric}. These images now circulate through storage services, sharing platforms, and processing pipelines where they can be copied, redistributed, or modified using diffusion-based editing tools that leave few visible traces. Establishing image provenance and detecting unauthorized manipulation have therefore become practical requirements rather than abstract concerns. Digital watermarking addresses this challenge by embedding imperceptible information that can later be recovered for attribution and verification \cite{cox1997secure,potdar2005survey}. Biometric imagery, however, imposes a constraint that ordinary photographs do not. The features that recognition systems rely on are precisely the ones a watermark risks disturbing, so any embedding that purchases robustness by perturbing identity structure defeats the purpose of protecting the image.

Diffusion models have become a dominant paradigm for image generation and representation learning \cite{ho2020denoising,song2020denoising,rombach2022high}, and recent watermarking methods exploit their latent spaces to improve imperceptibility and recoverability, including Stable Signature \cite{fernandez2023stable}, Tree-Ring Watermarking \cite{wen2023tree}, Gaussian Shading \cite{yang2024gaussian}, and VINE \cite{lu2025robust}. These methods are designed for general-purpose imagery. None evaluates whether a recognition system can still match the watermarked image to the correct identity, and none is explicitly optimized to preserve biometric recognition performance.

Robustness under attack depends on how watermark information is distributed within the latent representation, since conditioning mechanisms that concentrate the signal in a few latent directions are vulnerable to cropping, noise, and generative editing. Variational quantum circuits offer a conditioning mechanism with a different structure: entangling operations couple the encoded message across the full register so that the measured quantum features each carry a share of the encoded signal rather than isolating it \cite{schuld2015introduction,biamonte2017quantum,benedetti2019parameterized}. Hybrid quantum-classical models have demonstrated that such circuits can be trained within generative frameworks \cite{de2024towards}, but their application to watermarking, particularly for biometric image protection, remains unexplored.

We propose \textbf{Quantum Hidden Diffusion Watermarking (QHDM)}, a hybrid quantum-classical framework built on this observation. A 14-qubit variational circuit encodes a 64-bit watermark into quantum states, and the resulting quantum-conditioned features are fused into the latent bottleneck of a diffusion U-Net. The watermark is carried by distributed latent features that influence the denoising process rather than by pixel intensities or a localized code. A watermark extractor is trained jointly with the generator so that embedding and recovery are optimized against the same distortions. We evaluate QHDM on CelebA~\cite{liu2015deep}, FFHQ~\cite{karras2019style}, and SOCOFing~\cite{shehu2018sokoto} under practical distortions and diffusion-based editing attacks. The method achieves 99.1\% bit accuracy on clean images and 94.9\% under practical distortions and diffusion-based editing attacks, while face verification accuracy decreases by less than 1\% after watermark embedding. 

Our contributions are summarized as follows:

1. We propose \textbf{QHDM}, a diffusion watermarking framework in which a variational quantum circuit conditions the latent bottleneck, embedding watermark information through quantum-conditioned latent representations rather than direct pixel modification. To the best of our knowledge, this is among the first applications of variational quantum circuits to diffusion-based watermarking.

2. We demonstrate through extensive experiments on facial and fingerprint datasets that the framework achieves robust watermark recovery, high perceptual fidelity, and preservation of biometric utility under diverse distortions and editing operations.

%% file: files/2_related.tex
\begin{figure*}[!t]
\centering
\includegraphics[width=0.75\textwidth,height=0.7\textheight,keepaspectratio]{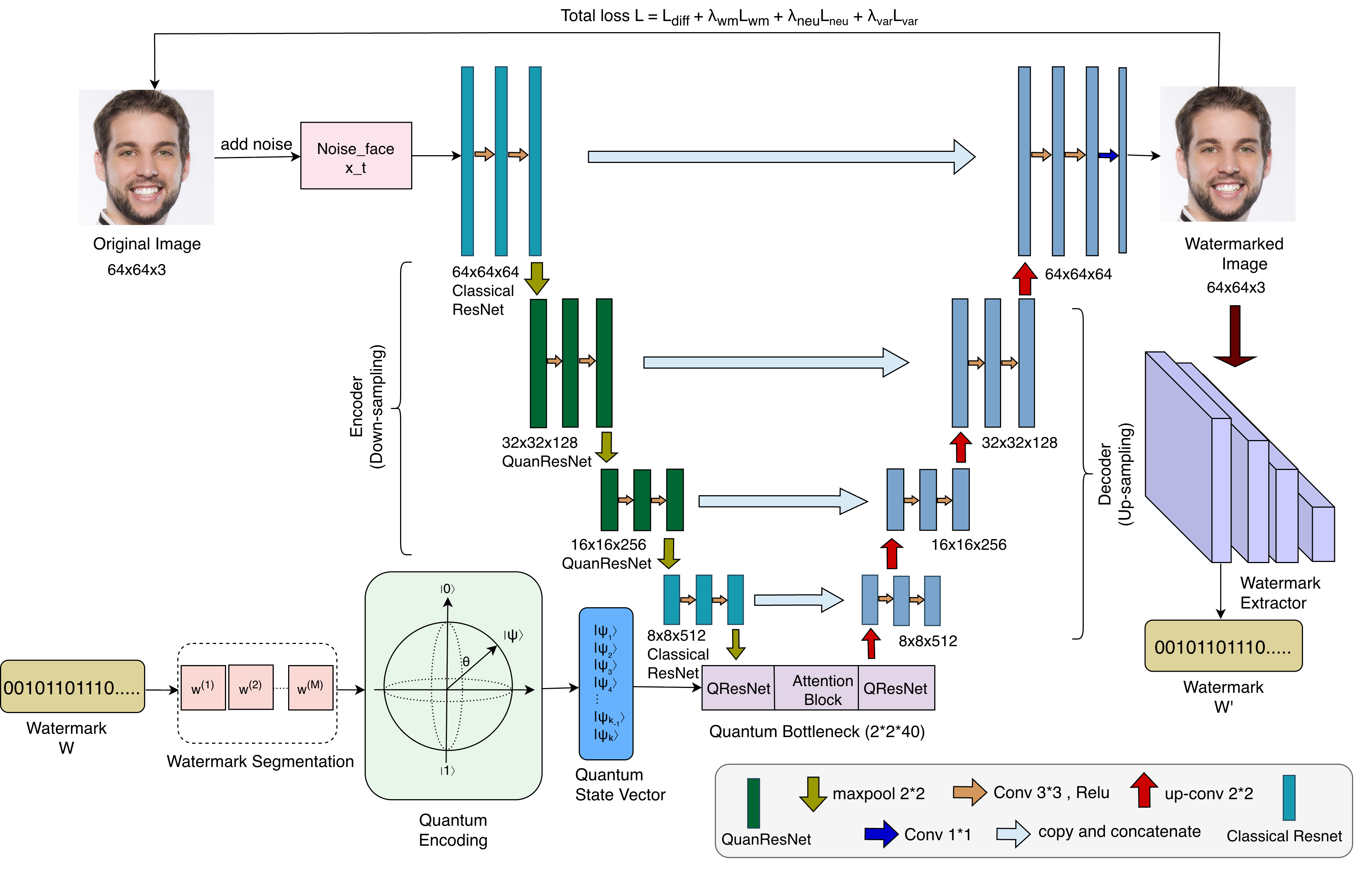}
\caption{Overview of the proposed QHDM framework. A 64-bit watermark is encoded into a quantum feature representation and fused with the bottleneck of a hybrid diffusion U-Net containing quantum-enhanced encoder and bottleneck modules. The resulting watermark-conditioned representation generates a visually faithful watermarked image while enabling reliable watermark recovery.}
\label{fig:qhdm_pipeline}
\end{figure*}

\noindent\textbf{Digital and Learning-Based Watermarking.}
Digital watermarking aims to embed hidden information into images while preserving perceptual quality and enabling reliable recovery under common distortions. Early approaches relied on spatial- and transform-domain techniques such as DCT, DWT, RDWT, and SVD, where watermark bits are embedded into stable image coefficients \cite{cox1997secure,barni1998dct,mohammad2008improved,vatsa2009feature}. While effective in controlled settings, these handcrafted methods require careful tuning and often degrade under complex transformations. Learning-based methods replace fixed rules with neural networks that jointly optimize watermark embedding and extraction. HiDDeN introduced an end-to-end differentiable framework with simulated attacks \cite{zhu2018hidden}, while RivaGAN, StegaStamp, and MBRS improved robustness through adversarial learning and end-to-end optimization \cite{zhang2019robust,tancik2020stegastamp,jia2021mbrs}. Recent methods such as TrustMark \cite{bui2025trustmark} further improve robustness and scalability. However, most approaches focus on generic natural images and do not explicitly address identity-sensitive biometric data.

\noindent\textbf{Watermarking in Diffusion and Generative Models.}
Diffusion models have enabled new directions for proactive watermarking by leveraging their strong latent representations. These models generate high-quality images through iterative denoising \cite{ho2020denoising,rombach2022high}, motivating watermarking during generation. Stable Signature demonstrated that fine-tuning the decoder of a latent diffusion model embeds persistent signatures for attribution \cite{fernandez2023stable}. Subsequent works such as Tree-Ring Watermarks, Gaussian Shading, RingID, EditGuard, and VINE explored latent-space, frequency-domain, and diffusion-guided watermark embedding strategies for improved robustness \cite{wen2023tree,yang2024gaussian,ci2024ringid,zhang2024editguard,lu2025robust}. Reverse diffusion has also been explored for watermark removal \cite{soni2025erasing}. These methods target generic images and do not address robust watermarking for biometric images.
\noindent\textbf{Watermarking for Biometric Images.}
Watermarking biometric images such as faces and fingerprints imposes strict constraints because embedding must preserve identity-critical features while maintaining image quality. Prior approaches embed information within fingerprint ridges, iris textures, or facial regions using classical signal processing techniques with limited robustness \cite{jain2006biometrics,uludag2004biometric,pankanti2002individuality}.

\noindent\textbf{Quantum and Hybrid Quantum-Classical Models.}
Quantum and hybrid quantum–classical models enable expressive latent representations and compact feature encoding \cite{biamonte2017quantum,schuld2015introduction,benedetti2019parameterized}. Recent work on hybrid quantum diffusion models demonstrates the feasibility of integrating quantum-conditioned transformations within generative frameworks \cite{de2024towards}. However, their application to watermarking remains largely unexplored. In particular, combining quantum-enhanced representations with diffusion models for robust, imperceptible watermark embedding has not been studied. In contrast, our \textit{QHDM} framework introduces a hybrid quantum–classical diffusion model with a quantum-enhanced bottleneck, enabling robust watermark embedding while preserving biometric utility.

%% file: files/4_methodology.tex
\subsection{Overview}

We propose \textbf{Quantum Hidden Diffusion Watermarking (QHDM)}, a hybrid quantum-classical framework that embeds binary information into images through a diffusion-based generative process. Given an input image $x_0 \in \mathbb{R}^{H \times W \times C}$ and a binary watermark $w \in \{0,1\}^{L}$, our goal is to produce a perceptually faithful image $\tilde{x}$ that encodes $w$ while enabling reliable recovery under common distortions.

The framework consists of two components: a hybrid quantum-conditioned diffusion generator $\mathcal{G}_{\theta}$ and a watermark extractor $\mathcal{D}_{\phi}$, as illustrated in Fig.~\ref{fig:qhdm_pipeline}. The proposed generator follows a hierarchical encoder-decoder diffusion U-Net in which early high-resolution stages remain classical, while quantum-enhanced residual modules are introduced after spatial downsampling for computational efficiency. Specifically, QuanResNet blocks are incorporated at the 32$\times$32 and 16$\times$16 resolution stages, where spatial downsampling yields semantically compact representations suitable for quantum-enhanced processing. The encoder then progressively downsamples and projects the resulting 8$\times$8$\times$512 feature representation to a compact 2$\times$2$\times$40 latent bottleneck, where QResNet blocks perform quantum-assisted watermark-conditioned latent fusion. The generator produces a watermarked image as:
\begin{equation}
\tilde{x}_0 = \mathcal{G}_{\theta}(x_t,t,w)
\label{eq:generator}
\end{equation}
where $\mathcal{G}_{\theta}$ denotes the diffusion generator conditioned on the noisy image $x_t$, diffusion timestep $t$, and watermark message $w$. The extractor recovers the embedded watermark from the generated image:
\begin{equation}
\hat{w} = \mathcal{D}_{\phi}(\tilde{x}_0),
\label{eq:extractor}
\end{equation}
where $\mathcal{D}_{\phi}$ denotes the watermark extractor and $\hat{w}$ is the recovered watermark message. The generator and extractor are jointly optimized within a unified diffusion framework. 

\subsection{Diffusion-Based Watermark Embedding}

QHDM adopts a conditional denoising diffusion framework. Given an input image $x_0$, the forward diffusion process progressively corrupts the image with Gaussian noise:

\begin{equation}
x_t = \sqrt{\bar{\alpha}_t}\,x_0 +
\sqrt{1-\bar{\alpha}_t}\,\epsilon,
\quad
\epsilon \sim \mathcal{N}(0,I),
\label{eq:forward}
\end{equation}

where $x_t$ denotes the noisy sample at diffusion timestep $t$, $x_0$ is the clean input image, $\bar{\alpha}_t$ is the cumulative diffusion schedule, and $\epsilon \sim \mathcal{N}(0,I)$ is Gaussian noise. During reverse diffusion, the denoising network predicts the added noise conditioned on the watermark message $w$:

\begin{equation}
\hat{\epsilon}_{\theta}
=
f_{\theta}(x_t,t,w),
\label{eq:noise_pred}
\end{equation}

The predicted noise component $\hat{\epsilon}_{\theta}$ from Eq.~(\ref{eq:noise_pred}) is subsequently used to recover an estimate of the clean image:

\begin{equation}
\hat{x}_0
=
\frac{x_t-\sqrt{1-\bar{\alpha}_t}\,\hat{\epsilon}_{\theta}}
{\sqrt{\bar{\alpha}_t}},
\label{eq:reconstruction}
\end{equation}

The reconstructed image estimate $\hat{x}_0$ is used for watermark supervision and robustness training.


\subsection{Hybrid Quantum Bottleneck}

The watermark conditioning mechanism in QHDM is 
implemented through a hybrid quantum bottleneck 
integrated at the lowest-resolution stage of the 
diffusion U-Net. Rather than being embedded directly in image space, the watermark is transformed into a quantum-conditioned latent representation and injected into the bottleneck, influencing the denoising process. The encoder progressively downsamples and projects the final $8\times8\times512$ feature map into a compact latent representation of size $2\times2\times40$ prior to quantum conditioning. Let $h_b \in \mathbb{R}^{40 \times 2 \times 2}$ denote this bottleneck feature map extracted from the encoder. 
To generate watermark-conditioned latent 
representations, we employ FQConv-based variational 
quantum circuits consisting of 14 qubits and three 
variational layers. The 64-bit watermark is first 
partitioned into multiple segments, sequentially 
encoded through a 14-qubit variational quantum 
circuit, and transformed into a quantum feature 
representation that is subsequently fused with the 
latent diffusion bottleneck. 

\noindent\textbf{Quantum State Encoding.}
The binary watermark $w \in \{0,1\}^{L}$, with 
$L=64$ in all experiments, is partitioned into 
five segments $\{w^{(1)}, w^{(2)}, w^{(3)}, 
w^{(4)}, w^{(5)}\}$, where each segment contains 
up to 14 bits. To accommodate the fixed 14-qubit 
variational circuit, the segments are processed 
sequentially through angle-encoding operations. 
Each segment is first mapped to a quantum state through angle encoding using the same 14-qubit angle-encoding scheme before being processed by the shared variational quantum circuit. This enables all watermark bits to be incorporated despite the limited qubit count. For each segment $w^{(k)}$, a watermark-conditioned 
quantum state is prepared as

\begin{equation}
\left|\psi_w^{(k)}\right\rangle
=
U_{\mathrm{enc}}
\left(w^{(k)}\right)
\left|0\right\rangle^{\otimes n_q},
\label{eq:qencode}
\end{equation}

where $U_{\mathrm{enc}}(\cdot)$ denotes the angle-encoding operation that maps the watermark segment to a quantum state, and $n_q=14$ is the number of qubits. This sequential encoding strategy enables the complete 64-bit watermark to be processed using a fixed 14-qubit variational circuit while preserving a compact quantum representation. The resulting quantum states $\{\left|\psi_w^{(k)}\right\rangle\}_{k=1}^{5}$ are subsequently processed by the trainable variational quantum circuit described below.

\begin{figure}[t]
    \centering
    
    \includegraphics[
        width=\columnwidth,
        height=0.45\textheight,
        keepaspectratio
    ]{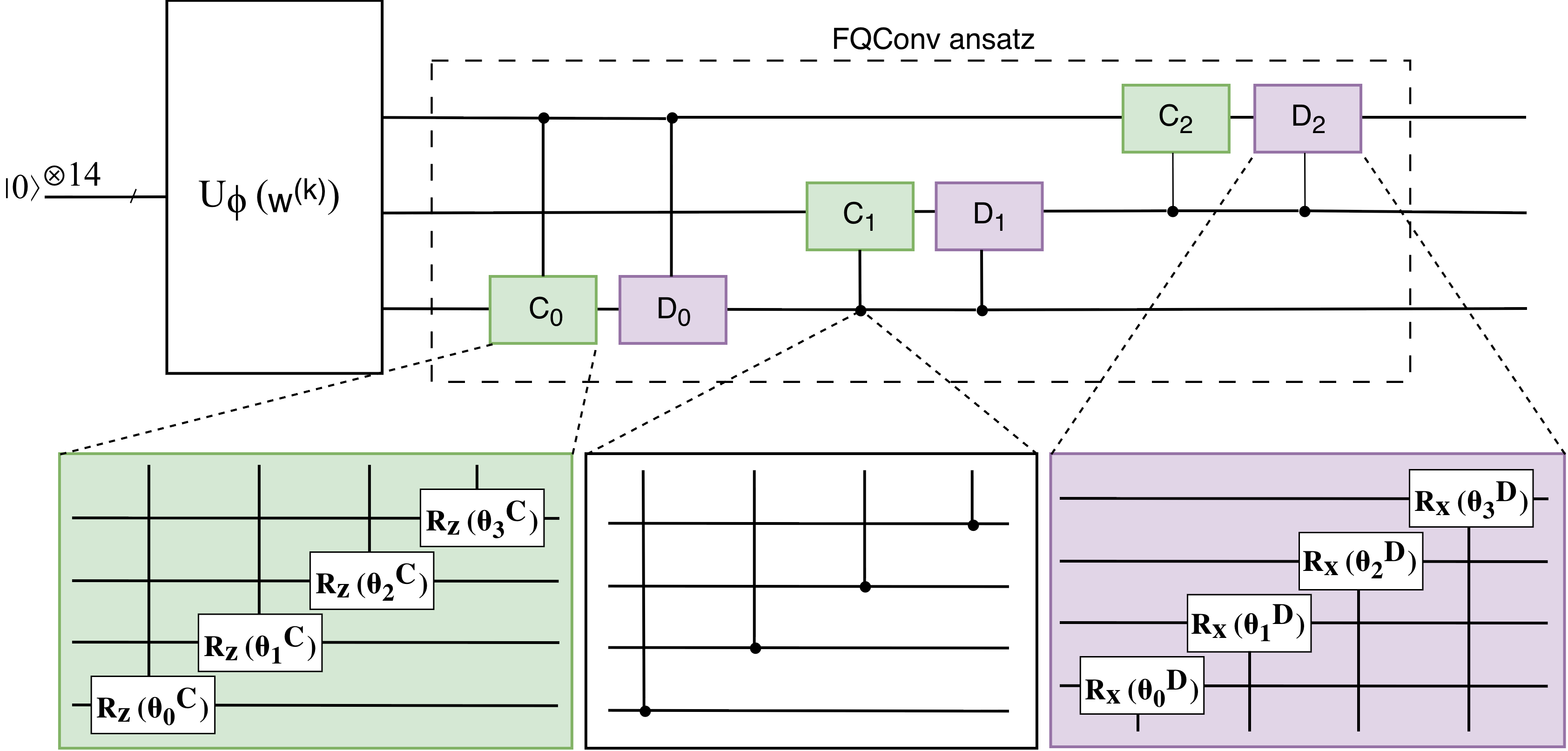}
    
    \caption{Illustration of the proposed FQConv-based variational quantum ansatz employed within the QuanResNet encoder modules and the bottleneck QResNet block. Watermark segments are transformed into quantum features through angle encoding and variational quantum processing before projection into the latent diffusion bottleneck for watermark-conditioned image generation.
    }
    
    \label{fig:fqconv_ansatz}
\end{figure}

\noindent\textbf{Variational Quantum Processing.}
The angle-encoded quantum state is subsequently processed using a trainable variational quantum circuit parameterized by $\theta_q$:

\begin{equation}
\left|\phi_w^{(k)}\right\rangle
=
U_{\theta_q}
\left|\psi_w^{(k)}\right\rangle ,
\label{eq:vqc}
\end{equation}

The variational transformation in Eq.~(\ref{eq:vqc}) is governed by the trainable parameters $\theta_q$. To obtain a classical representation for latent-space fusion, expectation measurements are performed in the Pauli-$Z$ basis:

\begin{equation}
q_{w}^{(k,i)}
=
\left\langle \phi_w^{(k)}
\right|
\hat{Z}_{i}
\left|
\phi_w^{(k)}
\right\rangle,
\label{eq:measurement}
\end{equation}

Expectation measurements are computed using  
Eq.~(\ref{eq:measurement}), where $\hat{Z}_{i}$ 
denotes the Pauli-$Z$ operator acting on the 
$i$-th qubit. The resulting expectation values form 
the classical feature representation, which is used for latent-space fusion.
The resulting segment-level quantum feature vectors 
are concatenated to form the final 
watermark-conditioned quantum representation $q_w$, 
which is subsequently projected and fused with the 
bottleneck features. The FQConv-based 
variational quantum ansatz used in the 
QuanResNet and QResNet modules is illustrated in 
Fig.~\ref{fig:fqconv_ansatz}.

\noindent\textbf{Latent Feature Injection.}
The quantum-derived watermark feature representation 
is projected into the latent bottleneck space and 
fused with the diffusion features as

\begin{equation}
h_b' = h_b + \alpha \cdot P(q_w),
\label{eq:inject}
\end{equation}

where $P(\cdot)$ denotes a learnable projection that maps the low-dimensional quantum feature 
vector $q_w$ to the channel dimension and spatial 
resolution of the diffusion bottleneck, enabling 
seamless fusion with the latent feature representation, 
and $\alpha$ controls the watermark embedding strength. The resulting latent representation $h_b'$ is then propagated through the decoder to reconstruct the watermarked image.


\subsection{Watermark Extraction}

Watermark recovery is performed using a lightweight convolutional decoder operating on the reconstructed image. During training, the watermark is extracted from $\hat{x}_0$ obtained through Eq.~(\ref{eq:reconstruction}), providing a stable supervision signal before final image generation. To improve robustness, randomly sampled image distortions are applied to $\hat{x}_0$ prior to extraction, exposing the decoder to perturbed watermarked images during optimization and improving robustness against the distortions and editing operations considered during evaluation. The extractor $\mathcal{D}_{\phi}$ consists of four convolutional layers with Swish activations and Group Normalization, followed by global average pooling, three fully connected layers, and a final sigmoid activation to produce bit-wise watermark probabilities:

\begin{equation}
p = \mathcal{D}_{\phi}(\hat{x}_0), \quad p \in [0,1]^L,
\label{eq:decoder}
\end{equation}

where $p_i$ denotes the predicted probability of the $i$-th watermark bit. The final binary watermark is recovered using

\begin{equation}
\hat{w}_i =
\begin{cases}
1, & p_i > \tau, \\
0, & \text{otherwise},
\end{cases}
\quad \tau = 0.6,
\label{eq:threshold}
\end{equation}

where $\tau=0.6$ is the decision threshold selected by ROC analysis on the CelebA validation split and used for all experiments. Using $\hat{x}_0$ instead of the final generated image provides a cleaner supervision signal, improving optimization and watermark recovery.


\subsection{Training Objective}

The proposed framework is trained end-to-end by jointly optimizing diffusion reconstruction and watermark decoding. The objective integrates multiple loss terms to ensure accurate image generation, reliable watermark recovery, and stable training.

\noindent\textbf{Diffusion Loss.} The diffusion model is trained using a noise prediction objective:
\begin{equation}
\mathcal{L}_{diff} =
\mathbb{E}_{x_0,t,\epsilon}
\left[
\|\epsilon - \hat{\epsilon}_{\theta}\|_2^2
\right],
\label{eq:ldiff}
\end{equation}

where $x_0$ is the training image, $t$ is the diffusion timestep, $\epsilon$ denotes Gaussian noise, and $\hat{\epsilon}_{\theta}$ is the predicted noise.  Minimizing this loss improves reconstruction.

\noindent\textbf{Watermark Loss.} During training, randomly sampled image distortions are applied to the reconstructed image before watermark extraction. The watermark loss is computed from the bit probabilities of the distorted image, encouraging the extractor to learn distortion-invariant representations. To encourage reliable watermark recovery, we use binary cross-entropy on the predicted bit probabilities:
\begin{equation}
\mathcal{L}_{wm} =
-\frac{1}{L}\sum_{i=1}^{L}
\left[
w_i \log p_i + (1-w_i)\log(1-p_i)
\right],
\label{eq:lwm}
\end{equation}

where $w$ denotes the ground-truth watermark and $p$ represents the predicted bit probabilities. Minimizing this loss improves watermark recovery accuracy.

\noindent\textbf{Regularization.} To prevent degenerate solutions and improve generalization, we introduce two regularization terms. The first is a neutral prediction loss:
\begin{equation}
\mathcal{L}_{neu} = \|\mathcal{D}_{\phi}(x_0) - 0.5\|_2^2,
\label{eq:lneu}
\end{equation}

where the target value $0.5$ represents maximum prediction uncertainty. This regularization encourages prediction uncertainty for non-watermarked images. The second term is variance regularization:   
\begin{equation}
\mathcal{L}_{var} = -\mathrm{Var}(\mathcal{D}_{\phi}(\hat{x}_0)),
\label{eq:lvar}
\end{equation}

where $\mathrm{Var}(\cdot)$ denotes the variance operator. Maximizing this term prevents prediction collapse and encourages informative watermark predictions.

\begin{table*}[t]
\centering
\small
\setlength{\tabcolsep}{3pt}

\begin{tabular}{|l|l|c|c|c|c|c|c|}
\hline
\textbf{Method} &
\textbf{Category} &
\textbf{PSNR $\uparrow$} &
\textbf{SSIM $\uparrow$} &
\textbf{LPIPS $\downarrow$} &
\textbf{FID $\downarrow$} &
\textbf{Bit Acc. (Clean)$\uparrow$} &
\textbf{Bit Acc. (Attacks)$\uparrow$} \\
\hline\hline

MBRS
& CNN-based
& 27.4
& 0.894
& 0.188
& 31.8
& 99.1
& 83.5 \\

StegaStamp
& Encoder-decoder
& 29.7
& 0.911
& 0.065
& 29.6
& 92.8
& 81.1 \\

RivaGAN
& GAN-based
& 40.4
& 0.970
& 0.049
& 27.4
& 78.6
& 72.0 \\

TrustMark
& Encoder-decoder
& \textbf{41.3}
& 0.991
& 0.006
& 25.9
& 89.7
& 84.8 \\

EditGuard
& Diffusion-based
& 37.6
& 0.941
& 0.017
& 25.2
& 85.2
& 78.7 \\

VINE-Base
& Diffusion-based
& 40.5
& \textbf{0.995}
& \textbf{0.003}
& \textbf{24.1}
& 95.8
& 89.7 \\

VINE-Robust
& Diffusion-based
& 37.3
& 0.993
& 0.006
& 24.8
& 99.1
& 93.0 \\

\textbf{QHDM (Ours)}
& \textbf{Quantum-hybrid diffusion}
& 38.5
& 0.989
& 0.007
& 24.4
& 99.1
& \textbf{94.9} \\

\hline
\end{tabular}

\caption{Comparison of watermarking methods under a unified $64\times64$ evaluation protocol with a fixed 64-bit watermark payload. Bit Acc. (Attacks) reports the average watermark recovery accuracy across all evaluated distortions and diffusion-based editing attacks. QHDM results are aggregated across the evaluated biometric datasets. $\uparrow$ and $\downarrow$ indicate that higher and lower values are preferred, respectively.}

\label{tab:comparison_methods}
\end{table*}

\begin{table*}[!t]
\centering
\footnotesize
\setlength{\tabcolsep}{4pt}
\renewcommand{\arraystretch}{1.1}

\resizebox{\linewidth}{!}{
\begin{tabular}{|l|c|c|c|c|c|c|}
\hline

\textbf{Dataset} &
\textbf{AUC (Before)} &
\textbf{AUC (After)} &
\textbf{Acc. (Before)} &
\textbf{Acc. (After)} &
\textbf{TAR@0.1\%FAR (Before)} &
\textbf{TAR@0.1\%FAR (After)}\\

\hline \hline

CelebA
& 0.9997
& 0.9995
& 99.92
& 99.79
& 99.94
& 99.81 \\

FFHQ
& 0.9998
& 0.9996
& 99.95
& 99.83
& 99.96
& 99.85 \\

LFW
& 0.9994
& 0.9990
& 99.82
& 99.68
& 99.84
& 99.61 \\

AgeDB-30
& 0.9912
& 0.9901
& 98.07
& 97.62
& 98.30
& 97.81 \\

CALFW
& 0.9772
& 0.9754
& 96.12
& 95.48
& 94.90
& 94.08 \\

CFP-FP
& 0.9997
& 0.9991
& 99.91
& 99.72
& 99.89
& 99.55 \\

\hline
\end{tabular}}

\caption{Face verification performance before and after watermark embedding using ArcFace embeddings. Higher values indicate stronger biometric verification performance before and after watermark embedding.}
\label{tab:verification_results}
\end{table*}
\begin{table}[t]
\centering
\footnotesize
\resizebox{\columnwidth}{!}{%
\begin{tabular}{|l|c|c|c|c|c|c|}
\hline
\textbf{Dataset} &
\textbf{BA (Clean)} &
\textbf{BA (Attack)} &
\textbf{BER $\downarrow$} &
\textbf{FID $\downarrow$} &
\textbf{PSNR $\uparrow$} &
\textbf{SSIM $\uparrow$} \\
\hline\hline

CelebA~\cite{liu2015deep}
& 98.9
& 93.9
& 0.011
& 26.7
& 37.6
& 0.984 \\

FFHQ~\cite{karras2019style}
& 99.1
& 94.3
& 0.009
& 24.8
& 38.2
& 0.989 \\

SOCOFing~\cite{shehu2018sokoto}
& 99.4
& 96.2
& 0.006
& 21.9
& 39.6
& 0.993 \\

\hline
\end{tabular}%
}
\caption{64-bit watermark performance across datasets. BA denotes Bit Accuracy. Higher values indicate better performance except for BER and FID, where lower values are preferred.}
\label{tab:dataset_results}
\end{table}

\noindent\textbf{Final Objective.} The training objective is defined as:
\begin{equation}
\mathcal{L} =
\mathcal{L}_{diff}
+ \lambda_{wm}\mathcal{L}_{wm}
+ \lambda_{neu}\mathcal{L}_{neu}
+ \lambda_{var}\mathcal{L}_{var},
\label{eq:final_loss}
\end{equation}

Eq.~(\ref{eq:final_loss}) jointly optimizes diffusion reconstruction, watermark recovery, and training stability. The weighting coefficients are fixed to $\lambda_{wm}=0.01$, $\lambda_{neu}=0.1$, and $\lambda_{var}=0.01$ for all experiments. The weight $\lambda_{wm}$ was selected based on the ablation study in Section~\ref{subsec:lambda_ablation}, while $\lambda_{neu}$ and $\lambda_{var}$ were fixed based on preliminary validation experiments. Joint optimization enables robust watermark embedding while preserving visual fidelity and reliable watermark recovery.


\subsection{Inference}

At inference time, the generator $\mathcal{G}_{\theta}$ produces a watermarked image $\tilde{x}_0$ through the learned reverse diffusion process conditioned on the watermark $w$. Watermark recovery is performed by applying the trained extractor $\mathcal{D}_{\phi}$ to the generated image using Eq.~(\ref{eq:extractor}). Unlike training, watermark supervision is not applied to the intermediate reconstruction $\hat{x}_0$, and decoding operates exclusively on the final generated image $\tilde{x}_0$. As a result, watermark verification can be carried out without access to the original image, ground-truth noise, or intermediate diffusion states.

%% file: files/5_experiments.tex
We evaluate \textit{QHDM} on multiple biometric benchmarks to assess watermark recovery, robustness, biometric utility, and cross-domain generalization. Results are averaged over the corresponding evaluation splits.


\subsection{Experimental Setup}

\paragraph{Datasets.}
Experiments are conducted on three biometric image datasets: CelebA~\cite{liu2015deep}, FFHQ~\cite{karras2019style}, and SOCOFing~\cite{shehu2018sokoto}. We use 160,000 face images from CelebA, 60,000 face images from FFHQ, and 54,000 fingerprint samples from SOCOFing. Identity preservation is further evaluated on the standard verification benchmarks LFW~\cite{huang2008labeled}, AgeDB-30~\cite{moschoglou2017agedb}, CALFW~\cite{zheng2017cross}, and CFP-FP~\cite{sengupta2016frontal}.

\noindent\textbf{Implementation Details.} All images are resized to $64\times64$, and each dataset is partitioned into 80\% training and 20\% testing subsets. A 64-bit binary watermark is embedded into every image. The proposed framework is implemented using JAX/Flax~\cite{bradbury2018jax} and trained on NVIDIA Tesla V100 GPUs with a batch size of 32. Hybrid quantum modules use noiseless PennyLane~\cite{bergholm2018pennylane} and Qiskit~\cite{kanazawa2023qiskit} simulators integrated into the JAX pipeline. All experiments employ simulated quantum circuits rather than physical quantum hardware. Optimization uses Adam for 100,000 iterations with a learning rate of $2\times10^{-4}$. Exponential moving average (EMA) updates with a decay factor of 0.995 are applied during training to improve stability. The diffusion model uses a cosine noise schedule with 1000 timesteps and DDPM-style denoising optimization. Training requires approximately 7 h 41 min. During inference, watermark embedding requires approximately 3.8 s per image, while watermark extraction requires approximately 30 ms per image.

\noindent\textbf{Evaluation Metrics.} Watermark recovery is evaluated using Bit Accuracy (Bit Acc.), Bit Error Rate (BER), and TPR@0.1\%FPR, where TPR (True Positive Rate) measures the proportion of watermarked images that are correctly identified at a fixed false positive rate of 0.1\%. Perceptual quality is assessed using PSNR, SSIM~\cite{wang2004image}, LPIPS~\cite{zhang2018unreasonable}, and FID~\cite{heusel2017gans}. Biometric utility is evaluated using standard verification and retrieval measures, including Accuracy, AUC, EER, TAR@0.1\%FAR, and Rank-$k$ retrieval accuracy.

\noindent\textbf{Attack Protocols.}
Robustness is evaluated under practical distortions including JPEG compression, cropping, random drop, blur, rotation, median filtering, Gaussian and salt-and-pepper noise, resizing, and brightness variation. Diffusion-based manipulations are evaluated using DiffPure~\cite{nie2022DiffPure}, SDEdit~\cite{Meng2021SDEditGI}, and ControlNet~\cite{zhang2023adding}. Detailed settings are provided in the supplementary.


\subsection{Comparison with Baselines}

We compare \textit{QHDM} with representative CNN-based, GAN-based, encoder-decoder, and diffusion-based watermarking approaches under a unified $64\times64$ evaluation protocol with a fixed 64-bit watermark payload. For a fair comparison, all baseline methods were retrained using the same image resolution, training protocol, watermark payload, and evaluation metrics. Table~\ref{tab:comparison_methods} summarizes the performance of the evaluated watermarking methods. Traditional approaches generally exhibit lower visual quality, whereas recent learning-based and diffusion-based methods offer stronger perceptual fidelity. TrustMark~\cite{bui2025trustmark} and VINE-Base~\cite{lu2025robust} attain strong perceptual metrics, while VINE-Robust~\cite{lu2025robust} prioritizes robustness against distortions at the cost of a modest decline in visual quality. \textit{QHDM} achieves the highest watermark recovery accuracy under both clean and distorted conditions while maintaining perceptual quality comparable to recent watermarking approaches. In particular, it achieves higher bit accuracy under distortions and editing attacks than VINE-Robust~\cite{lu2025robust} without a corresponding degradation in PSNR, SSIM, LPIPS, or FID. These results suggest that the proposed quantum-hybrid latent embedding strategy improves watermark persistence while preserving image realism. Overall, \textit{QHDM} demonstrates a strong robustness-fidelity trade-off across the evaluated methods. Additional robustness comparisons and runtime analysis are provided in the supplementary material.


\begin{figure*}[!t]
\centering

\begin{minipage}{0.49\textwidth}
\centering
\includegraphics[width=\linewidth]{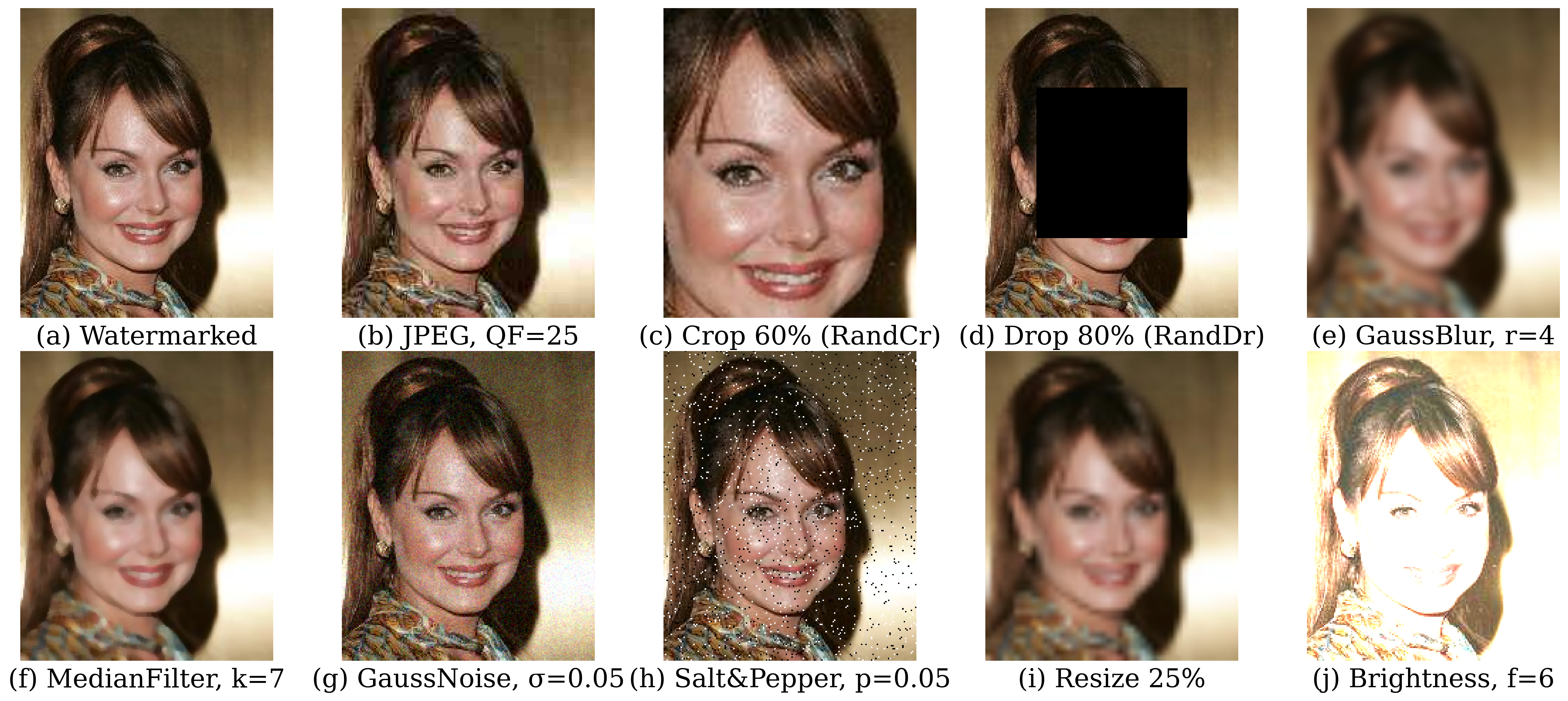}
\end{minipage}
\hfill
\begin{minipage}{0.49\textwidth}
\centering
\includegraphics[width=\linewidth]{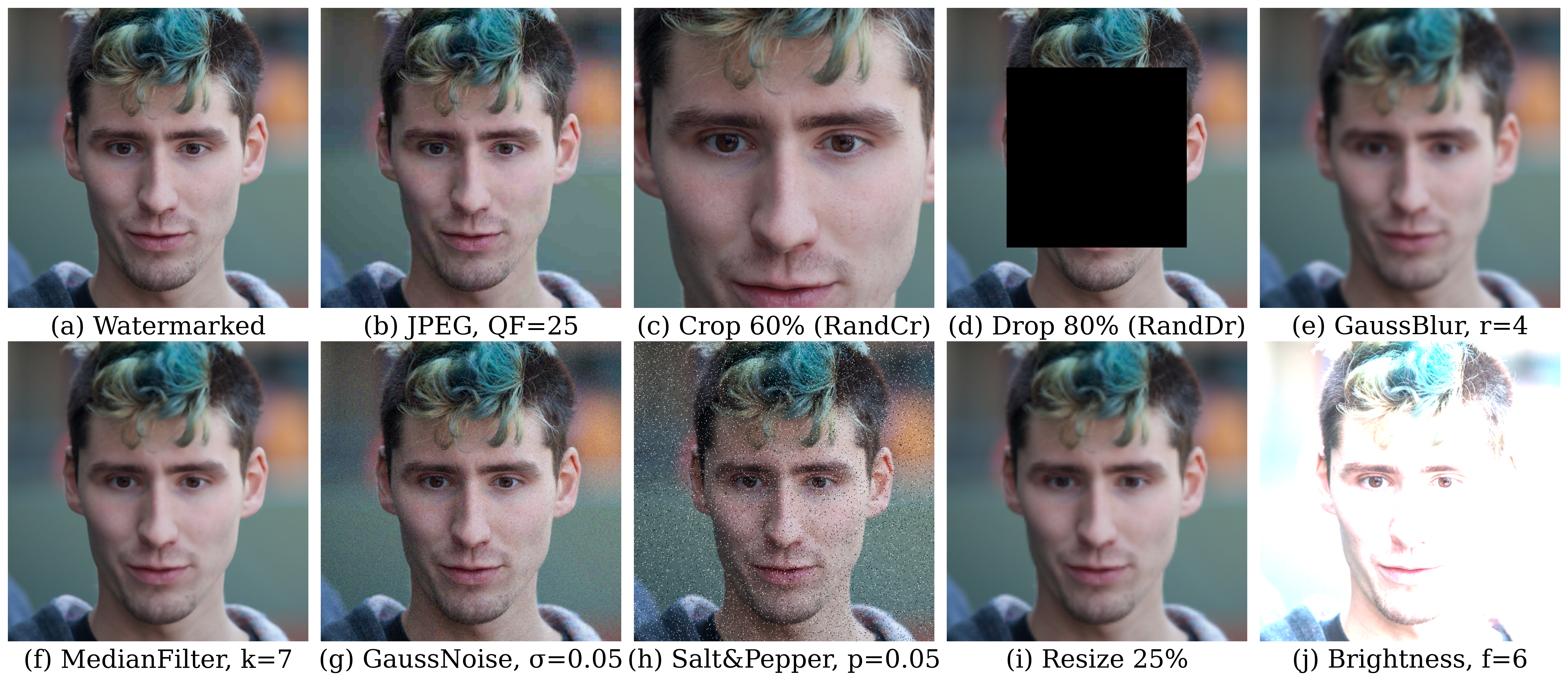}
\end{minipage}

\caption{Qualitative robustness examples on the CelebA (left) and FFHQ (right) datasets under JPEG compression, random cropping, random drop occlusion, Gaussian blur, median filtering, Gaussian noise, salt-and-pepper noise, resizing, and brightness variation.}
\label{fig:qualitative_vis}
\end{figure*}

\begin{figure*}[t!]
\centering
\includegraphics[
    width=\textwidth,
    height=0.28\textheight,
    keepaspectratio
]{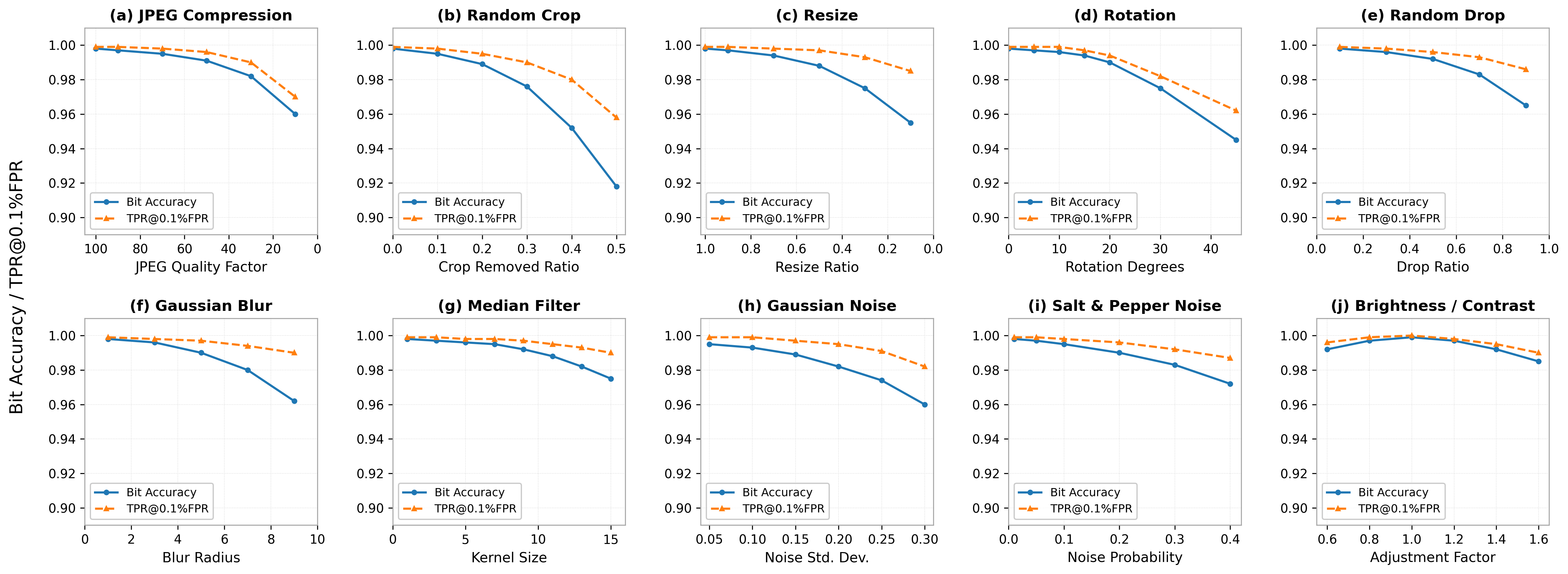}
\caption{Robustness analysis of \textit{QHDM} under progressively increasing image distortions. Results are reported in terms of Bit Accuracy and TPR@0.1\%FPR across JPEG compression, random cropping, resizing, rotation, random drop occlusion, Gaussian blur, median filtering, Gaussian noise, salt-and-pepper noise, and brightness/contrast adjustments.}
\label{fig:attacks}
\end{figure*}

\subsection{Evaluation Across Biometric Datasets}

We evaluate the proposed framework on heterogeneous biometric datasets comprising facial imagery (CelebA~\cite{liu2015deep} and FFHQ~\cite{karras2019style}) and fingerprint data (SOCOFing~\cite{shehu2018sokoto}). The quantitative results for a fixed 64-bit payload are presented in Table~\ref{tab:dataset_results}. The proposed method achieves consistently high watermark recovery across all datasets, with clean bit accuracy exceeding 98\% and strong robustness to image distortions. Among the facial datasets, FFHQ achieves slightly higher watermark recovery and perceptual quality than CelebA. On the fingerprint dataset, the proposed method also achieves high watermark recovery and robustness while preserving image quality. These results indicate effective generalization across heterogeneous biometric modalities while maintaining reliable watermark recovery and high perceptual quality.

\subsection{Face Verification}

To evaluate biometric identity preservation, we perform face verification using ArcFace embeddings from the InsightFace recognition implementation~\cite{deng2019arcface} on the training-domain datasets (CelebA~\cite{liu2015deep} and FFHQ~\cite{karras2019style}) together with the standard LFW~\cite{huang2008labeled}, AgeDB-30~\cite{moschoglou2017agedb}, CALFW~\cite{zheng2017cross}, and CFP-FP~\cite{sengupta2016frontal} benchmarks. As shown in Table~\ref{tab:verification_results}, watermark embedding causes only marginal degradation in verification performance. The smallest performance drop is observed on CelebA and FFHQ, indicating that identity-discriminative features are well preserved. Similar trends are observed on the standard verification benchmarks despite their greater variations in pose, age, and imaging conditions. Overall, the consistently high AUC, verification accuracy, and TAR@0.1\%FAR before and after watermark embedding demonstrate that the proposed framework effectively preserves biometric identity while maintaining robust watermark recovery. Additional fingerprint verification, face identification, and face detection evaluations are provided in the supplementary.

\subsection{Robustness Under Distortions}

\begin{figure}[!t]
\centering
\includegraphics[
    width=0.49\textwidth,
    height=0.19\textheight,
    keepaspectratio
]{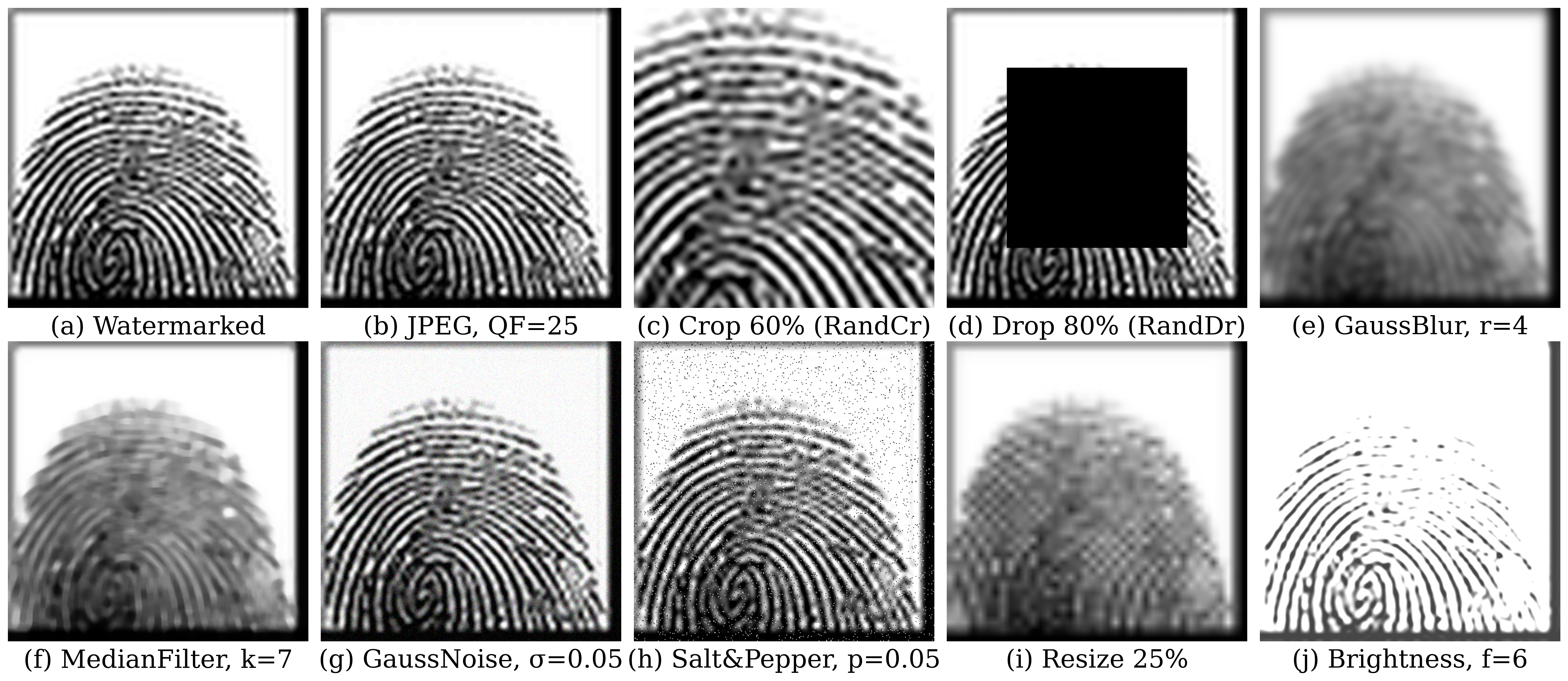}
\caption{Qualitative robustness examples on the SOCOFing fingerprint dataset under JPEG compression, random cropping, random drop occlusion, Gaussian blur, median filtering, Gaussian noise, salt-and-pepper noise, resizing, and brightness variation.}
\label{fig:soco_vis}
\end{figure}

\textit{QHDM} demonstrates strong robustness against both conventional image distortions and diffusion-based editing attacks. Fig.~\ref{fig:attacks} illustrates the impact of increasing attack strength on watermark recovery. Representative examples are shown in Figs.~\ref{fig:qualitative_vis} and~\ref{fig:soco_vis}. The watermarked images remain visually similar to the originals while preserving biometric structures under diverse attack conditions, demonstrating robust watermark recovery without perceptual degradation. Although performance decreases with stronger distortions, JPEG compression, median filtering, Gaussian blur, resizing, and brightness variations have limited effect on watermark extraction. Larger degradations are observed under cropping, rotation, occlusion, and noise perturbations; however, both Bit Accuracy and TPR@0.1\%FPR remain  well above chance levels across the evaluated distortion range. Similar trends are observed for diffusion-based manipulations, including DiffPure~\cite{nie2022DiffPure}, SDEdit~\cite{Meng2021SDEditGI}, and ControlNet~\cite{zhang2023adding}, where reliable watermark recovery is maintained despite increasing editing strength. Additional robustness comparisons, attack analyses, and implementation details are provided in the supplementary.

\subsection{Ablation Study}

We perform ablation studies to evaluate the influence of key design choices in \textit{QHDM}, including the watermark supervision weight, embedding strength, watermark payload length, and diffusion injection timestep. All ablations follow the same training and evaluation protocol as the main experiments. Additional studies of the quantum bottleneck, diffusion injection timestep, and watermark payload length are provided in the supplementary material.


\paragraph{Effect of Watermark Supervision Weight}
\label{subsec:lambda_ablation}
We analyze the impact of the watermark supervision coefficient $\lambda_{wm}$, which controls the balance between watermark robustness and perceptual image quality. Results in Table~\ref{tab:ablation_lambda} show that increasing $\lambda_{wm}$ improves watermark recovery under distortions but gradually reduces perceptual quality. Smaller values preserve image fidelity but produce weaker watermark signals, whereas larger values improve watermark recovery at the expense of visual quality. Although $\lambda_{wm}=0.05$ achieves the highest robustness, it noticeably reduces image quality. Accordingly, $\lambda_{wm}=0.01$ provides the best balance between robustness and perceptual fidelity and is used in all subsequent experiments.


\begin{table}[t]
\centering
\small

\setlength{\tabcolsep}{4pt}
\begin{tabular}{|l|c|c|c|}
\hline
$\lambda_{wm}$ &
\textbf{Attack Bit Acc.} &
\textbf{BER $\downarrow$} &
\textbf{PSNR (dB)} \\
\hline \hline
0.005 & 88.7 & 0.113 & 39.1 \\
0.010 & 93.9 & 0.061 & 37.6 \\
0.050 & 94.6 & 0.054 & 35.2 \\
\hline
\end{tabular}
\caption{Effect of watermark supervision weight $\lambda_{wm}$ on watermark robustness and perceptual quality on CelebA~\cite{liu2015deep}. Increasing $\lambda_{wm}$ improves watermark recovery performance at the expense of reduced visual quality.}
\label{tab:ablation_lambda}
\end{table}

\begin{table}[t]
\centering
\small
\setlength{\tabcolsep}{4pt}
\begin{tabular}{|l|c|c|c|}
\hline
$\alpha$ &
\textbf{Bit Acc. (Clean)} &
\textbf{PSNR (dB)} &
\textbf{SSIM} \\
\hline \hline

0.02 & 90.4 & 39.2 & 0.989 \\
0.05 & 98.9 & 37.6 & 0.984 \\
0.10 & 99.0 & 34.6 & 0.965 \\

\hline
\end{tabular}
\caption{Effect of embedding strength $\alpha$ on watermark recovery and perceptual quality on CelebA~\cite{liu2015deep}. Increasing $\alpha$ improves watermark recovery performance while reducing perceptual fidelity, as reflected by lower PSNR and SSIM values.}
\label{tab:ablation_alpha}
\end{table}

\paragraph{Effect of Embedding Strength}

We evaluate the embedding strength parameter $\alpha$, which controls the magnitude of the watermark signal injected into the latent bottleneck. Results in Table~\ref{tab:ablation_alpha} show that increasing $\alpha$ improves watermark recovery performance but reduces perceptual quality. Lower embedding strengths preserve image fidelity yet produce weaker watermark signals, whereas larger values improve watermark recovery at the cost of increased visual distortion. We observe that $\alpha=0.05$ provides the most favorable balance between robustness and perceptual quality, achieving substantially higher watermark recovery than $\alpha=0.02$ while maintaining considerably better visual fidelity than $\alpha=0.10$. Therefore, $\alpha=0.05$ is used in all subsequent experiments.

%% file: files/9_conclusion.tex
This work examined whether quantum-conditioned representations can strengthen watermarking for biometric images. Our findings indicate that they can. Introducing a variational quantum circuit at the bottleneck of a diffusion U-Net allows the watermark to be carried by latent features rather than pixels. The embedded message remains recoverable under compression, cropping, noise, and diffusion-based editing, while image quality and recognition accuracy remain nearly unchanged across face and fingerprint data. The result we consider most significant is the balance achieved: where earlier methods traded robustness against fidelity, QHDM narrows this trade-off within a single framework. Consistent performance across two structurally distinct modalities further suggests that the latent embedding strategy captures properties of biometric imagery that generalize beyond a specific data type.

Several directions remain open. The current quantum module operates on noiseless simulators with a limited number of qubits, since quantum state representations grow exponentially with circuit size. The module is therefore restricted to compact latent features. Embedding also inherits the sequential sampling cost of diffusion models, which limits throughput in large-scale deployments. Future work will investigate more scalable quantum representations that can operate on higher-dimensional latent spaces, evaluation on near-term quantum devices, and faster sampling strategies to reduce embedding time. Extending the framework to additional modalities such as iris and voice, and studying its resilience against adaptive adversaries aware of the watermarking scheme, are further steps toward practical deployment in biometric protection systems.

\section*{Acknowledgements}

This work is supported by Srijan: Centre of Excellence on GenAI at IIT Jodhpur, India, with funding from the IndiaAI Mission and Meta.